\pdfoutput=1
\documentclass{article}
\usepackage{microtype}\usepackage{graphicx}\usepackage{booktabs}\usepackage{amsmath}\usepackage{amssymb}\usepackage{xcolor}\usepackage{hyperref}
\usepackage[preprint]{icml2026}
\newcommand{\etal}{et al.}\newcommand{\nHeld}{167}
\newcommand{\nSystems}{15}
\newcommand{\topScore}{98.5}
\newcommand{\topTableRight}{99.7}
\newcommand{\taggerScore}{66.5}
\newcommand{\taggerSafe}{77.8}
\newcommand{\taggerTableRight}{16.5}
\newcommand{\parserScore}{95.4}
\newcommand{\parserSafe}{97.0}
\newcommand{\oursScore}{93.1}
\newcommand{\oursSafe}{90.4}
\newcommand{\oursLo}{89.8}
\newcommand{\oursHi}{95.6}
\newcommand{\oursTableRight}{88.8}
\newcommand{\oursUsd}{0.0026}
\newcommand{\nChecked}{393}
\newcommand{\parserTwoScore}{95.2}
\newcommand{\doclingScore}{93.1}
\newcommand{\oursSetA}{97.6}
\newcommand{\doclingSetA}{96.1}
\newcommand{\nSpeedDocs}{56}
\newcommand{\nSpeedPages}{67}
\newcommand{\speedOursDigital}{0.006}
\newcommand{\speedOursScan}{0.11}
\newcommand{\speedNextName}{PyMuPDF4LLM}
\newcommand{\speedNextDigital}{0.07}
\newcommand{\speedNextScanName}{Marker 2}
\newcommand{\speedNextScan}{0.19}
\newcommand{\oursScanText}{90.5}
\newcommand{\doclingScanText}{99.6}
\newcommand{\nAHeldDocs}{90}
\newcommand{\nADocs}{150}
\newcommand{\nAGroups}{25}
\newcommand{\nAScans}{40}
\newcommand{\nBDocs}{40}
\newcommand{\nSpeedScans}{14}
\newcommand{\nAKinds}{10}
\newcommand{\nHeldDocs}{167}
\newcommand{\nRealHeldDocs}{77}
\newcommand{\nResamples}{10,000}
\newcommand{\taggerDigital}{80.4}
\newcommand{\nDigital}{135}
\newcommand{\oursVsTop}{$-$5.4}
\newcommand{\oursVsTopLo}{$-$10.0}
\newcommand{\oursVsTopHi}{$-$1.4}
\newcommand{\oursVsTagger}{+26.5}
\newcommand{\oursVsTaggerLo}{18.9}
\newcommand{\oursVsTaggerHi}{32.8}
\newcommand{\oursDigital}{94.3}%
\newcommand{\furtherOurs}{88.3}
\newcommand{\furtherOursLo}{82.4}
\newcommand{\furtherOursHi}{93.3}
\newcommand{\furtherOursTables}{69.4}
\newcommand{\furtherDocling}{92.5}
\newcommand{\furtherDoclingTables}{83.1}
\newcommand{\furtherParser}{92.8}
\newcommand{\furtherParserTwo}{93.9}
\newcommand{\furtherPages}{50}
\newcommand{\furtherAll}{100}
\newcommand{\furtherSites}{80}%
\newcommand{\cheaperBy}{34{,}000}
\newcommand{\fasterBy}{1{,}600}
\newcommand{\topUsdPer}{88.84}
\newcommand{\topSecPer}{11.0}
\newcommand{\fasterScanBy}{100}%
\newcommand{\realOurs}{86.1}
\newcommand{\realOursLo}{79.4}
\newcommand{\realOursHi}{91.9}
\newcommand{\realDocling}{88.2}
\newcommand{\realFable}{96.0}
\newcommand{\realTagger}{68.9}
\newcommand{\hardOursScore}{92.8}
\newcommand{\hardDoclingScore}{93.0}
\newcommand{\noTablePages}{113}
\newcommand{\falseOurs}{4}
\newcommand{\falseDocling}{13}
\newcommand{\falsePaddle}{17}
\newcommand{\falseMineru}{10}
\newcommand{\falseMarker}{22}
\newcommand{\weightRankLo}{7}
\newcommand{\weightRankHi}{9}
\newcommand{\weightOf}{14}
\newcommand{\veraOursBut}{115}
\newcommand{\veraTagger}{144}%
\newcommand{\fableGap}{5.4}
\newcommand{\veraPct}{86}

\icmltitlerunning{Pareto-Efficient PDF Accessibility for Blind and Low-Vision Users}
\begin{document}
\twocolumn[
\icmltitle{Towards ADA Title II Compliance: Pareto-Efficient PDF Accessibility for Blind and Low-Vision Users}
\begin{icmlauthorlist}
\icmlauthor{Benjamin C. Liu}{}
\end{icmlauthorlist}
\begin{center}\vskip -0.04in Stanford University School of Medicine\end{center}
\vskip 0.12in
\begin{center}
{\includegraphics[width=.9\textwidth]{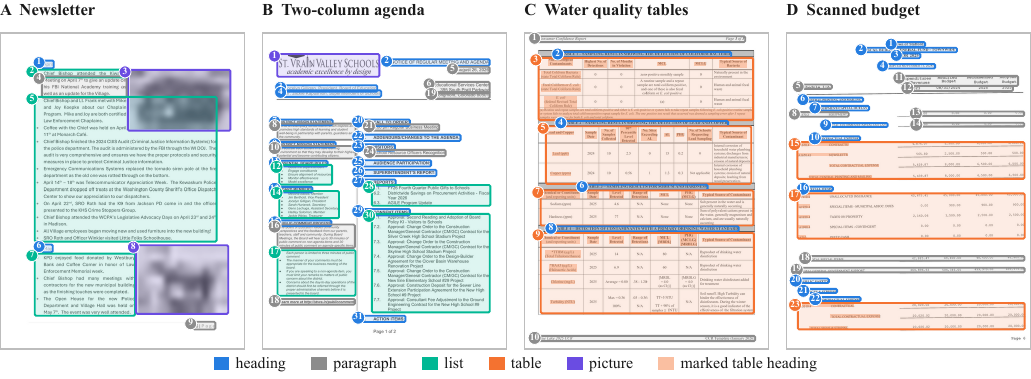}}
\end{center}
\vskip -0.06in
\refstepcounter{figure}\label{fig:pages}{\small\noindent\textit{Figure \thefigure.} \textbf{Examples of government documents tagged by our tool.} (A) Newsletter. (B) Two-column agenda. (C) Water quality report. (D) Scanned budget. Colored regions represent the tag assigned to each block, and numbers represent the reading order. Examples include errors, such as a list that is divided after its first line (A) and column headings placed outside of their table (D). Photographs were blurred to protect privacy.\par}
\vskip 0.1in
]
\makeatletter\global\icml@noticeprintedtrue\makeatother
{\let\thefootnote\relax\footnotetext{\hspace*{-\footnotesep}\textit{Preprint, December 22, 2026.} Correspondence to: Benjamin C. Liu \textless{}bencliu@stanford.edu\textgreater{}.}}
\begin{figure*}[t]
\centering
\includegraphics[width=\textwidth]{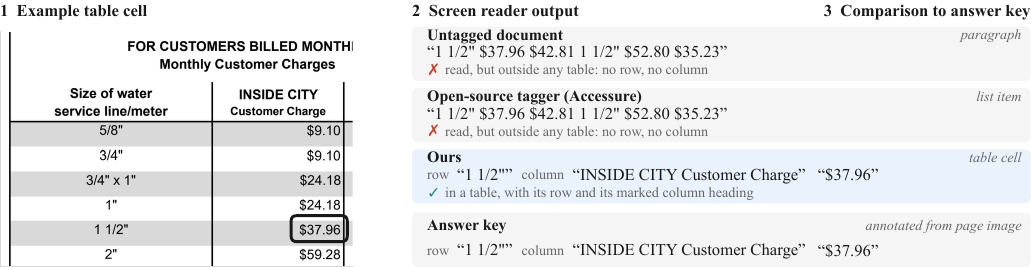}
\caption{\textbf{Overview of our evaluation framework.} (1) Example of a table cell from a schedule of water rates. (2) Content provided to a screen reader for the same cell by the untagged document, an open-source tagger, and our tool. (3) Each output is compared against the answer key. This example was selected from the development set for illustration.}
\label{fig:listeners}
\end{figure*}
\begin{abstract}
\textbf{Objectives.} Blind and low-vision users rely on screen readers to access Portable Document Format (PDF) files, which require embedded structure tags that most public documents lack. Vision-language models and document parsers can recover document structure accurately, but at substantial latency and cost. We propose a geometry-based, CPU-only tool for tagging PDFs and compare its accuracy, latency, and cost against existing methods.
\textbf{Methods.} We constructed a benchmark of \nHeldDocs\ held-out government documents (\nAHeldDocs\ synthetic, \nRealHeldDocs\ real) and evaluated our tool against \nSystems\ existing tools and models on text coverage, reading order, headings, lists, and tables, in accordance with criteria from the Web Content Accessibility Guidelines (WCAG) 2.1.
\textbf{Results.} Our tool achieved an overall score of \oursScore\ (95\% CI \oursLo--\oursHi), compared to \topScore\ for the best-performing vision-language model and \taggerScore\ for the best open-source tagging tool. Differences between our tool and the leading open-source document parsers (\doclingScore--\parserScore) were not statistically significant. Our tool required a median of \speedOursDigital\ seconds per digital page and \speedOursScan\ seconds per scanned page, at an estimated cost of \$\oursUsd\ per 1{,}000 pages, making it the fastest and least expensive method evaluated. Our tool was therefore Pareto-efficient, as no other method was both less expensive (or faster) and at least as accurate. Relative to the leading parsers, our tool was 31--65 times less expensive and 46--912 times faster on digital pages; relative to the best-performing vision-language model, it was approximately \cheaperBy\ times less expensive. In an external test set of \furtherPages\ real documents, our tool trailed the leading parsers (\furtherOurs\ compared to \furtherDocling--\furtherParserTwo), primarily due to errors in tables.
\textbf{Conclusion.} Geometry-based tagging may substantially lower the latency and cost of PDF accessibility relative to both open-source tools and vision-language models, with accuracy comparable to that of leading parsers. Human review remains necessary, particularly for tables.
\end{abstract}

\section{Introduction}
\label{sec:intro}

Portable Document Format (PDF) files are widely used for public documents, including meeting agendas, budgets, permit forms, and water quality reports. Blind and low-vision users access these documents with screen readers, which convert text into speech or braille. To navigate a document effectively, a screen reader relies on tags, which are embedded labels that specify headings, lists, table cells, and the order in which content should be read. When tags are absent, text is read in the order in which it happens to be stored, and scanned pages are not read at all. In a review of the most visited public websites in Luxembourg, 59\% of sampled PDFs covered by national accessibility law were untagged~\citep{luxembourg2023pdf}.

Accessibility of public documents is also becoming a legal requirement. In 2024, the U.S. Department of Justice adopted the Web Content Accessibility Guidelines (WCAG) 2.1 Level AA~\citep{wcag21} as the technical standard for state and local governments under Title II of the Americans with Disabilities Act~\citep{doj2024rule,cfr35}. Compliance dates begin on April 26, 2027 for public entities serving populations of 50{,}000 or more, and on April 26, 2028 for smaller entities~\citep{doj2026extension}. Meeting this standard is challenging for small governments, which publish new documents every week and often retain only the final PDF.

Existing approaches address this problem only in part. Interactive tools such as PAVE guide users through the repair of individual files~\citep{doblies2014pave,schmittkoopmann2025pave2}, but they require manual effort for each document. Other methods generate tags automatically from the original source file~\citep{mowar2026itagpdf}, which is often unavailable. In contrast, document parsers and vision-language models can recover structure directly from a page with high accuracy~\citep{auer2024docling,poznanski2025olmocr,ouyang2025omnidocbench}. However, these methods return a separate text file rather than an accessible version of the original document, and their computational cost can be prohibitive at scale. To our knowledge, no previous study has compared the accuracy, latency, and cost of these approaches for making government documents accessible.

\begin{figure*}[t]
\centering
\includegraphics[width=\textwidth]{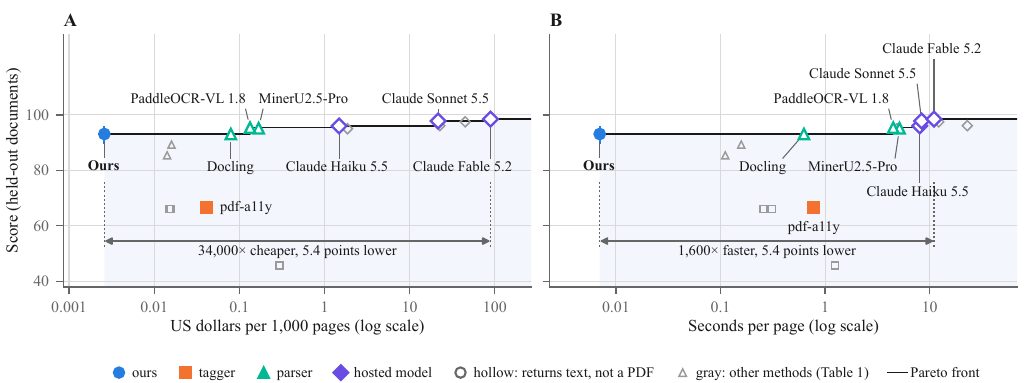}
\caption{\textbf{Pareto curves of accuracy against cost and latency.} (A) Overall score vs. estimated cost per 1{,}000 pages. (B) Overall score vs. median latency per page. Solid lines represent the Pareto frontier. Annotations compare our tool (Ours) to the best-performing vision-language model at the median page. Latency for hosted models includes network time, and cost estimates for local tools exclude GPU use.}
\label{fig:cost}
\end{figure*}

We propose a geometry-based tool that recovers document structure from the position, size, and style of text and writes the corresponding tags into the original PDF (Figure~\ref{fig:pages}). Our tool runs entirely on a CPU and does not require a learned layout model. To evaluate our approach, we constructed a benchmark of synthetic and real government documents (Figure~\ref{fig:listeners}) and compared our tool against \nSystems\ existing tools, including open-source taggers, document parsers, and vision-language models. We show that a geometry-based approach can achieve accuracy comparable to that of leading open-source parsers while being faster and less expensive than every parser, tagger, and vision-language model that we evaluated (Figure~\ref{fig:cost}). Overall, our work advances efforts to make public documents accessible to blind and low-vision users at scale.

\section{Methods}
\label{sec:methods}

\subsection{Study Design}
\label{sec:bench}

We designed a benchmark to measure what a screen reader user would receive after a document is processed by each tool (Figure~\ref{fig:listeners}). Our dataset included 410 documents from two sources: synthetic documents (n=\nADocs) and real documents collected from government websites (n=260). Synthetic documents were generated from \nAGroups\ page designs that span \nAKinds\ common types of government documents, such as agendas, budgets, and forms, of which \nAScans\ were converted into scanned images with simulated rotation, blur, and noise. Real documents each consisted of a single page and were published by municipalities, counties, and school and special districts across the United States. Existing tags, titles, and file names were removed from all real documents prior to evaluation.

To prevent overlap between development and testing, we divided our dataset at the level of page designs and source files, such that no design or file appeared in both sets. Our development set included 143 documents (60 synthetic, 83 real), and our held-out test set included \nHeldDocs\ documents (\nAHeldDocs\ synthetic, \nRealHeldDocs\ real). To assess generalizability, we collected the remaining \furtherAll\ real documents from \furtherSites\ websites after our evaluation was complete, of which \furtherPages\ were randomly reserved as an external test set and \furtherPages\ were used for qualitative analysis. Unless stated otherwise, we report results on the held-out test set.

\subsection{Answer Keys}
\label{sec:keys}

Each page was paired with an answer key that lists its headings, paragraphs, list items, and tables in reading order. For each table, the key also includes up to eight cell values with their corresponding row and column labels. Answer keys for synthetic documents were derived programmatically from the source of each page. Answer keys for real documents were annotated from page images with Claude, a family of vision-language models that we also evaluate in this study, and were then manually verified by the author. We discuss the implications of this choice in Section~\ref{sec:discussion}.

\subsection{Scoring}
\label{sec:scoring}

We evaluated each output against its answer key with five metrics, each of which corresponds to a WCAG 2.1 success criterion (Figure~\ref{fig:listeners}). Our metrics included (1) text, which quantifies the proportion of content blocks that are read; (2) order, which quantifies the largest proportion of blocks read in the correct sequence; (3) headings, which measures the F1 score of heading detection; (4) lists, which quantifies the proportion of list items that are tagged as such; and (5) tables, which quantifies the proportion of cell values placed under the correct row and column labels. We defined the overall score as a weighted average of the five metrics, with weights of 0.30, 0.25, 0.15, 0.10, and 0.20, respectively. In contrast to similarity-based metrics such as TEDS~\citep{zhong2020teds}, our table metric directly assesses whether a user who navigates to a cell would hear the correct value and labels.

We also report three secondary metrics. Readability is defined as the unweighted mean of the five metrics multiplied by the table metric, and was introduced after most comparison results had been observed. We considered a document ``not misled'' if no content was omitted and no table value was lost, misread, or associated with an incorrect label. A stricter variant additionally required each value to be associated with a tagged row and column label.

\subsection{Benchmarked Tools}

We compared our tool against three categories of existing methods. The first category included four open-source taggers that write tags into PDFs: Accessure 1.0.2, OpenDataLoader PDF 2.5.25, pdf-a11y 2.10.0, and accesspdf 1.2.1. The first three share a common underlying engine, and none perform optical character recognition (OCR) on scanned pages. The second category included document parsers that convert PDFs into structured text: Docling 2.159.1~\citep{auer2024docling}, PyMuPDF4LLM 2.3, Marker 2~\citep{marker}, MinerU2.5-Pro~\citep{niu2025mineru25}, and PaddleOCR-VL 1.8~\citep{cui2025paddleocrvl}. The third category included hosted vision-language models from the Claude and Gemini families, each of which received an image of the page and a fixed prompt that requested structured output. In addition, we used plain text extraction as a baseline.

Where configuration choices were required, we selected the setting that favored the comparison method. For example, we used the best-performing development configuration for Docling and PyMuPDF4LLM, and we treated the first row of a table as a header for parsers that do not identify headers. Of the methods evaluated, only our tool and the open-source taggers return a tagged PDF.

\subsection{Geometry-Based Tagging Framework}
\label{sec:method}

Our tool takes an untagged PDF as input and returns the same document with embedded tags, along with a report of items that require human review. A PDF page is represented as a stream of drawing commands. We first parse this stream with a scanner written in Rust, which records the position of each command and the location, size, and style of the associated text. Text commands that span multiple table columns are divided at the gaps between columns, and nested drawings that contain text are expanded.

To recover document structure, we next apply a fixed set of rules to the page geometry, which does not require a learned layout model. Reading order is determined by dividing the page along vertical gutters. Tables with visible borders are reconstructed from their grid lines, while borderless tables are identified from consecutive rows with aligned columns. Headings are identified by font size, weight, capitalization, and wording, and lists are identified by their markers and indentation.

For scanned pages, we recover text with three lightweight OCR networks adapted from PP-OCRv6~\citep{zhang2026ppocrv6}, which detect lines, recognize characters, and re-examine uncertain numbers, respectively. We finetuned the first two networks on our own pages, and recognized text is added to the page as an invisible layer.

Finally, we write tags around the original drawing commands, which are copied without modification. To verify that the original content is preserved during this step, we compute a digest of the drawing commands on each page before and after writing, and no file is returned if the two digests differ.

\begin{table*}[t]
\centering
\footnotesize
\setlength{\tabcolsep}{4pt}
\begin{tabular}{@{}lllrrlrrrrr@{}}
\toprule
Method & Family & PDF & $n$ & Readability & Score [interval] & Not misled & Strict & \$/1{,}000 p. & s/page & Peak MB \\
\midrule
Claude Fable 5.2 & hosted & no & 167 & \textbf{96.2} & \textbf{98.5} {\scriptsize [97, 99]} & \textbf{99.4} & \textbf{98.8} & 88.84 & 11.00 & -- \\
Claude Sonnet 5.5 & hosted & no & 167 & 93.7 & 97.8 {\scriptsize [96, 99]} & 98.8 & 97.6 & 21.56 & 8.38 & -- \\
Claude Opus 5.5 & hosted & no & 167 & 91.3 & 97.5 {\scriptsize [95, 99]} & 98.8 & 97.6 & 44.83 & 12.21 & -- \\
Gemini Helium, medium & hosted & no & 121 & 87.7 & 96.1 {\scriptsize [92, 98]} & 99.2 & 97.5 & 22.57 & 22.91 & -- \\
Claude Haiku 5.5 & hosted & no & 167 & 83.4 & 96.0 {\scriptsize [93, 98]} & 98.8 & 95.8 & 1.48 & 8.04 & -- \\
PaddleOCR-VL 1.8 & parser & no & 167 & 89.5 & 95.4 {\scriptsize [93, 97]} & 97.0 & 94.6 & 0.13 & 4.48 & 4586 \\
MinerU2.5-Pro & parser & no & 167 & 91.3 & 95.2 {\scriptsize [93, 97]} & 96.4 & 95.2 & 0.17 & 5.15 & 7653 \\
Gemini 3.1 Flash-Lite & hosted & no & 167 & 91.2 & 95.0 {\scriptsize [92, 98]} & 94.6 & 93.4 & 1.86 & 4.87 & -- \\
Docling & parser & no & 167 & 79.6 & 93.1 {\scriptsize [89, 96]} & 91.6 & 87.4 & 0.08 & 0.63 & 4088 \\
\textbf{Ours} & this work & yes & 167 & 84.0 & 93.1 {\scriptsize [90, 96]} & 90.4 & 87.4 & \textbf{0.0026} & \textbf{0.007} & 738 \\
Docling (default export) & variant & no & 167 & 79.5 & 92.9 {\scriptsize [89, 96]} & 86.8 & 83.8 & -- & -- & -- \\
Marker 2 & parser & no & 167 & 77.8 & 89.3 {\scriptsize [84, 94]} & 69.5 & 68.3 & 0.016 & 0.16 & 1892 \\
PyMuPDF4LLM & parser & no & 167 & 53.7 & 85.4 {\scriptsize [81, 89]} & 77.2 & 73.1 & 0.014 & 0.11 & 873 \\
pdf-a11y & tagger & yes & 167 & 15.1 & 66.5 {\scriptsize [62, 72]} & 77.8 & 59.9 & 0.041 & 0.78 & 556 \\
OpenDataLoader & tagger & yes & 167 & 15.1 & 66.1 {\scriptsize [62, 71]} & 77.8 & 59.9 & 0.015 & 0.31 & 274 \\
Accessure & tagger & yes & 167 & 15.1 & 66.1 {\scriptsize [62, 71]} & 77.8 & 59.9 & 0.015 & 0.26 & 288 \\
accesspdf & tagger & yes & 167 & 0 & 45.7 {\scriptsize [43, 48]} & 78.4 & 48.5 & 0.29 & 1.24 & \textbf{152} \\
Plain text & baseline & no & 167 & 0 & 43.4 {\scriptsize [41, 46]} & 79.0 & 48.5 & -- & -- & -- \\%

\bottomrule
\end{tabular}
\caption{\textbf{Performance of all methods on the held-out test set.} Overall score is reported with 95\% confidence intervals. ``PDF'' indicates whether a method returns a tagged PDF, and $n$ is the number of documents completed. For local tools, cost, latency, and peak memory were measured on our speed benchmark; for hosted models, cost and latency were computed across all requests. Failed pages were scored as empty (five for Gemini 3.1 Flash-Lite and one for Marker 2). Bolding indicates the best value among methods that completed all documents.}
\label{tab:results}
\end{table*}%

\subsection{Optimizations}
\label{sec:opt}

To reduce computational requirements, we incorporated several optimizations. First, neural networks are invoked only for pages without extractable text, which allows digital pages to be processed with geometric rules alone. Second, drawing commands are parsed in compiled Rust code and copied as byte ranges, which avoids the need to re-render or re-encode page content. Third, we reduced the size of our OCR networks by restricting their output to English characters and quantizing most of the convolutional layers in the two smaller networks to 8-bit integers. Finally, lines and pages in scanned documents are processed in parallel, with all steps performed on a CPU.

\begin{figure}[t]
\centering
\includegraphics[width=\columnwidth]{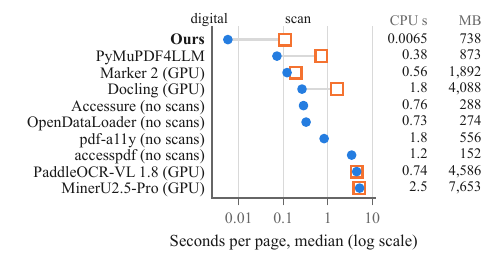}
\caption{\textbf{Speed comparisons across local tools.} Median latency per page is shown for digital pages (circles) and scanned pages (squares), with median CPU time per page and peak memory. Tools labeled ``no scans'' do not perform OCR.}
\label{fig:speed}
\end{figure}

\subsection{Cost and Speed}
\label{sec:costmethod}

We measured the latency of all local tools on the same \nSpeedDocs\ development documents (\nSpeedPages\ pages, including \nSpeedScans\ scanned documents) with a single Apple M5 Pro laptop. Docling, Marker 2, MinerU2.5-Pro, and PaddleOCR-VL used the integrated GPU, while all other tools used only the CPU. Startup time was excluded for local tools, while for hosted models we report the median time per page across all requests, which includes network and client overhead.

We estimated the cost of local tools from measured CPU time and peak memory at published cloud computing prices (Google Cloud Run, December 2026), and the cost of hosted models from token usage at list prices. These estimates do not account for GPU use, storage, or data transfer, and therefore represent lower bounds for local tools. We defined the Pareto frontier as the set of methods for which no alternative was both less expensive (or faster) and at least as accurate.

\begin{figure*}[t]
\centering
\raisebox{-.5\height}{\includegraphics[width=.485\textwidth]{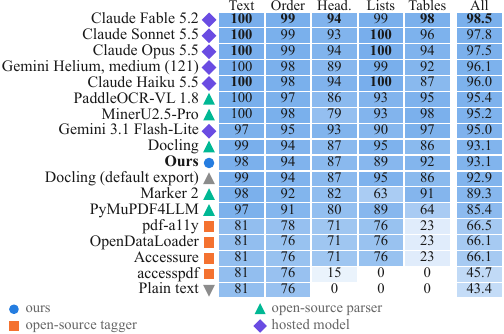}}\hfill\raisebox{-.5\height}{\includegraphics[width=.5\textwidth]{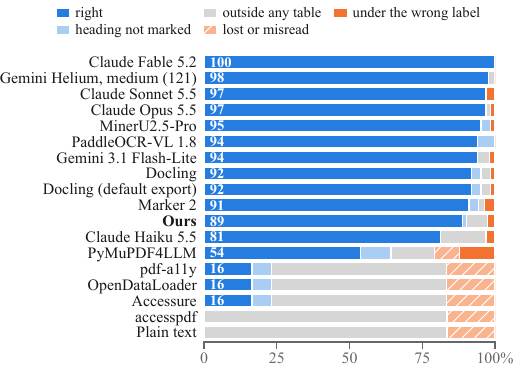}}
\caption{\textbf{Performance comparisons by metric and table outcome.} (Left) Scores for each metric. (Right) Outcomes for numerical table values, as a percentage of all values evaluated. Values in parentheses indicate the number of documents completed, if fewer than \nHeld.}
\label{fig:tasks}
\end{figure*}

\subsection{Statistical Analysis}
\label{sec:stats}

Since documents that share a page design or source file are not independent, we estimated 95\% confidence intervals (CI) with \nResamples\ bootstrap resamples at the level of page designs and source files, stratified by data source. We compared pairs of methods with paired bootstrap differences on the same documents and applied a Bonferroni correction for multiple comparisons. Differences were considered statistically significant if the corrected confidence interval excluded zero. For the external test set, intervals were computed at the level of individual documents.

\section{Results}
\label{sec:results}

\subsection{Performance}

Our tool achieved an overall score of \oursScore\ (95\% CI \oursLo--\oursHi) on the held-out test set (Table~\ref{tab:results}). Performance was comparable to that of Docling (\doclingScore), and differences from PaddleOCR-VL (\parserScore) and MinerU2.5-Pro (\parserTwoScore) were not statistically significant. Our tool significantly outperformed the best open-source tagger, pdf-a11y (\taggerScore; difference \oursVsTagger, corrected CI \oursVsTaggerLo\ to \oursVsTaggerHi). Claude Fable 5.2 achieved the highest overall score (\topScore), significantly exceeding that of our tool (difference \oursVsTop, corrected CI \oursVsTopLo\ to \oursVsTopHi).

Part of the gap between our tool and the open-source taggers was attributable to scanned documents, which the taggers could not read. When we restricted our analysis to the \nDigital\ digital documents, our tool achieved a score of \oursDigital, compared to \taggerDigital\ for pdf-a11y. We observed the largest differences in tables, for which the taggers correctly associated few values with their labels (Figure~\ref{fig:tasks}).

\subsection{Cost and Speed}

Our tool was the fastest and least expensive method that we evaluated (Figure~\ref{fig:cost}), with an estimated cost of \$\oursUsd\ per 1{,}000 pages. Among open-source tools, estimated costs were 5--16 times higher for PyMuPDF4LLM, Marker 2, and three of the four taggers, 31--65 times higher for the leading parsers (Docling, PaddleOCR-VL, and MinerU2.5-Pro), and 113 times higher for accesspdf. Notably, these estimates exclude the GPU used by Marker 2 and the leading parsers, and therefore understate their cost. Claude Fable 5.2 cost an estimated \$\topUsdPer\ per 1{,}000 pages, corresponding to an approximately \cheaperBy-fold reduction in cost for a \fableGap-point reduction in overall score. Claude Haiku 5.5, a less expensive model, achieved a score of 96.0 at approximately 570 times the cost of our tool.

Median latency was \speedOursDigital\ seconds for digital pages and \speedOursScan\ seconds for scanned pages (Figure~\ref{fig:speed}). On digital pages, our tool was 13 times faster than the next fastest tool (\speedNextName, \speedNextDigital\ seconds) and 46--912 times faster than the leading parsers. On scanned pages, the next fastest tool that performs OCR (\speedNextScanName) required \speedNextScan\ seconds with GPU acceleration. Relative to Claude Fable 5.2, which required a median of \topSecPer\ seconds per page, our tool was approximately \fasterBy\ times faster at the median page and \fasterScanBy\ times faster for scanned pages. However, our tool recovered less text than Docling on scanned documents (\oursScanText\% compared to \doclingScanText\%).

\begin{figure*}[t]
\centering
\includegraphics[width=\textwidth]{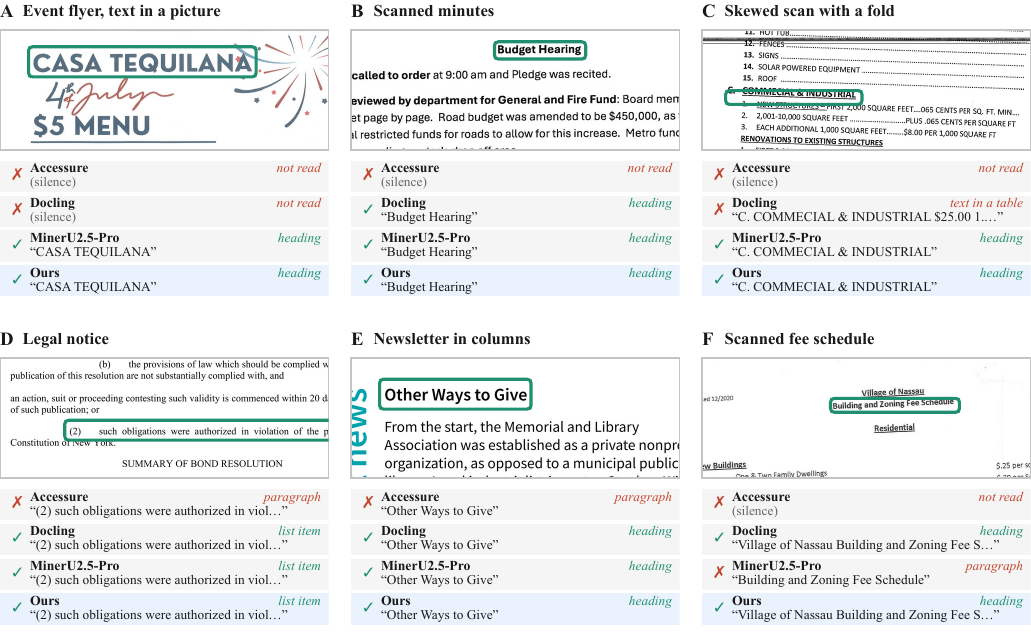}
\caption{\textbf{Examples of heading and list parsing across tools.} One heading or list item is outlined in each document (A--F), with the corresponding output of an open-source tagger, two document parsers, and our tool (Ours) shown below. Examples were selected to illustrate documents for which our tool was correct and are not representative of overall performance.}
\label{fig:composite}
\end{figure*}

\subsection{Performance on Synthetic and Real Documents}
\label{sec:real}

Performance differed substantially between synthetic and real documents, with our tool achieving a score of \oursSetA\ on synthetic documents and \realOurs\ (95\% CI \realOursLo--\realOursHi) on the \nRealHeldDocs\ real documents, compared to \doclingSetA\ and \realDocling\ for Docling. Although several parsers and vision-language models achieved higher scores than our tool on real documents, only the difference from Claude Fable 5.2 (\realFable) was statistically significant, and our tool continued to outperform pdf-a11y (\realTagger).

We observed similar trends in our external test set (n=\furtherPages). Our tool achieved a score of \furtherOurs\ (95\% CI \furtherOursLo--\furtherOursHi), compared to \furtherDocling\ for Docling, \furtherParser\ for PaddleOCR-VL, and \furtherParserTwo\ for MinerU2.5-Pro. This gap was largely attributable to tables, for which our tool achieved a score of \furtherOursTables, compared to \furtherDoclingTables\ for Docling. This result suggests that fixed geometric rules may be less effective for tables in real documents.

\subsection{Performance on Tables}

Of \nChecked\ numerical table values, our tool placed \oursTableRight\% under the correct row and column labels, compared to \topTableRight\% for Claude Fable 5.2 and \taggerTableRight\% for pdf-a11y (Figure~\ref{fig:tasks}, right). At the document level, \oursSafe\% of outputs from our tool were not misled, compared to \parserSafe\% for PaddleOCR-VL and \taggerSafe\% for pdf-a11y. On the \noTablePages\ pages without tables, our tool produced fewer erroneous tables (\falseOurs) than MinerU2.5-Pro (\falseMineru), Docling (\falseDocling), PaddleOCR-VL (\falsePaddle), and Marker 2 (\falseMarker).

\subsection{Sensitivity Analysis}
\label{sec:robust}

To determine whether our findings depend on how performance is measured, we performed additional analyses. First, our table metric does not penalize a method if a column label is absent from its entire output. When we removed this exception, overall scores changed minimally for our tool (\oursScore\ to \hardOursScore) and Docling (\doclingScore\ to \hardDoclingScore). Second, we recomputed overall scores under 10{,}000 randomly sampled metric weights. Our tool ranked between \weightRankLo th and \weightRankHi th of \weightOf\ methods in 95\% of samples and above all open-source taggers in every sample.

We also compared our findings to those of veraPDF~\citep{verapdf}, a widely used validator of the PDF/UA-1 accessibility standard. Notably, \veraTagger\ of \nHeld\ documents (\veraPct\%) tagged by pdf-a11y passed validation, despite an overall score of \taggerScore\ in our benchmark. In contrast, no documents tagged by our tool passed, as our tool intentionally omits the identifier that declares conformance, while \veraOursBut\ documents exhibited no other violations. These results suggest that automated validation alone may be insufficient to determine whether a document is usable, consistent with recent work~\citep{jain2026pdfa11ymut}.

\subsection{Qualitative Analysis}

To examine how tools differ in their treatment of headings and lists, we performed a qualitative analysis of real documents (Figure~\ref{fig:composite}). In scanned documents (B, C, F) and in a flyer with text embedded in an image (A), Accessure returned no text, as it does not perform OCR. In digital documents (D, E), Accessure recovered the text but tagged both a heading and a list item as paragraphs, which would prevent a user from navigating to them directly. Among document parsers, we observed that Docling omitted the title of the flyer and placed a section heading within a table, while MinerU2.5-Pro labeled the title of a fee schedule as a paragraph. In contrast, our tool correctly identified each of these elements, although the examples were selected to illustrate documents for which it was correct.

\section{Discussion}
\label{sec:discussion}

In this study, we showed that a geometry-based, CPU-only approach can tag government documents with accuracy comparable to that of leading open-source parsers, while being faster and less expensive than every open-source parser, tagger, and vision-language model that we evaluated. While the best-performing vision-language model achieved a higher overall score (\topScore\ compared to \oursScore), it was approximately \cheaperBy\ times more expensive. Our tool also returns a tagged version of the original PDF, which none of the parsers or vision-language models provide. These advantages are particularly relevant to small governments and institutions with large archives of untagged documents, for which cost may determine whether documents are made accessible at all.

However, the performance of our tool was not uniform across document elements. Our tool was comparable to open-source parsers in text coverage and reading order, but trailed in tables on our external test set. One possible explanation for this is that our approach relies on fixed geometric rules, whereas parsers such as Docling and MinerU2.5-Pro learn table structure from large annotated datasets. Real documents contain merged cells, irregular spacing, and missing borders that are difficult to anticipate with rules alone. Since a value associated with the wrong label may be more harmful to a user than a value that is absent, it is important for tables to be reviewed by a person prior to publication.

We observed a similar limitation in scanned documents, for which our tool recovered less text than Docling. This difference may reflect the size of our OCR networks, which were reduced to operate efficiently on a CPU. As scanned pages also accounted for most of our computational cost, larger networks could improve text recovery at the expense of latency. In practice, the appropriate balance may depend on the proportion of scanned documents within an archive. Institutions that primarily publish digital documents may benefit most from our approach, whereas archives composed largely of scans may warrant a slower but more accurate method.

Our work builds upon previous studies of document accessibility and parsing. Kumar \etal\ reported that few scholarly PDFs meet accessibility criteria~\citep{kumar2024crisis} and evaluated the ability of language models to assess accessibility~\citep{kumar2025benchmark}. Wang \etal\ characterized the needs of blind and low-vision readers of scientific papers~\citep{wang2021needs}. Benchmarks such as OmniDocBench~\citep{ouyang2025omnidocbench}, PureDocBench~\citep{li2026puredocbench}, and ParseBench~\citep{zhang2026parsebench,doulcet2026parsebench2} evaluate the quality of extracted content, but do not evaluate whether a tagged PDF can be navigated with a screen reader. Our finding that most documents tagged by pdf-a11y passed validation despite low scores further underscores the need for evaluation methods that reflect the experience of the user.

Our approach may offer a scalable path for small governments to work toward compliance with ADA Title II. More than 90{,}000 local governments operate in the United States~\citep{census2022governments}, many of which have limited staff and budgets for document remediation. As our tool does not require a GPU or a paid model, it can be run on a standard local computer, without specialized hardware, usage fees, or the transfer of documents to an external service. We intend to distribute our tool free of charge, which may help to democratize access to document remediation for organizations that could not otherwise afford it.

We speculate that a freely available tool could help thousands of governments and organizations make progress toward ADA compliance at little to no software cost, although staff time for human review would still be required. In turn, this could benefit many of the estimated 7 million people in the United States who live with visual acuity loss or blindness~\citep{flaxman2021prevalence}. Potential applications include notices and informational materials for food assistance, health care, housing, voting, and taxes, several of which are named in the federal rule as services that must be accessible~\citep{doj2024rule}. For example, adults with vision impairment have more than twice the odds of experiencing food insecurity~\citep{kumar2023food}, which underscores the importance of accessible materials for programs such as the Supplemental Nutrition Assistance Program (SNAP; formerly food stamps). Similarly, prior studies identified accessibility barriers across state COVID-19 vaccine websites~\citep{alismail2021vaccine,jo2022vaccine}. As many of these services also rely on fillable forms, which we did not evaluate in our benchmark, further work is needed to assess our tool in these settings.

Our study faces several limitations. Firstly, we did not recruit blind or low-vision participants or test our outputs with a screen reader. Our metrics are derived from document tags and should be interpreted as a proxy for accessibility, and user studies are needed to determine whether our findings translate to improved access. Secondly, answer keys for real documents were annotated with a vision-language model and manually verified by a single author. As models from the same family were evaluated in this study, their performance may still be overestimated on real documents, and future work should incorporate independent annotation by multiple reviewers. Thirdly, we developed our tool and benchmark in parallel, and the results of the comparison methods were known before our final evaluation. A prior version of our tool had also been evaluated on \nBDocs\ of the real documents in our held-out test set, and our scoring code was revised during development before it was finalized. In addition, our synthetic documents were designed with knowledge of our tool, which may partially explain its stronger performance on them. We therefore report results separately for real documents and for an external test set collected after our evaluation. Fourthly, four websites contributed documents to both our development and held-out test sets, although no source file was shared. Our benchmark also contains a limited number of tables, consists of English documents from the United States, and does not penalize extraneous text, and we did not evaluate commercial tools. Finally, in an analysis performed after our evaluation, we found that our tool returned documents without readable text or a warning when letters were drawn as shapes rather than encoded as text. We have since corrected this error, but the correction is not reflected in our results.

Tagging alone does not guarantee compliance with accessibility law. Several WCAG criteria require human judgment, including the quality of image descriptions, and exceptions depend on the nature of the document and publishing entity~\citep{wcag21,cfr35}. In future work, we hope to evaluate our tool with blind and low-vision users, extend our benchmark to clinical documents such as consent forms and patient education materials, and incorporate learned models for table recognition.

We used artificial intelligence (AI) tools, including Claude (Anthropic), to assist with implementation, experimentation, and writing. All work was supervised by the author, who reviewed and approved the study design, analyses, and final manuscript.

\section{Conclusion}
\label{sec:conclusion}

In this paper, we presented a geometry-based, CPU-only tool for tagging PDFs and a benchmark for evaluating document accessibility. In \nHeldDocs\ held-out government documents, our tool achieved accuracy comparable to that of open-source document parsers and exceeded that of existing open-source taggers, at a lower latency and cost than all other methods evaluated. However, our tool trailed the leading parsers on our external test set, primarily due to errors in tables. With human review, our approach may offer a practical first step toward making public documents accessible to blind and low-vision users.

\end{document}